\documentclass[12pt,preprint,times]{elsarticle}
\usepackage{color}
\usepackage{multirow}
\usepackage[utf8]{inputenc}

\usepackage[psamsfonts]{amssymb}
\usepackage{amsmath}
\usepackage[all]{xy}
\usepackage{graphicx}
\usepackage{float}
\usepackage{xspace}
\usepackage{url}
\usepackage{comment}

\usepackage{rotating}
\input{epsf}

\begin{document}

\begin{frontmatter}

\title{Behavior, super-spreading, and the dynamics of infectious diseases: an example from COVID-19}

\author[ecosistemas,pladema,conicet]{Mario Ignacio Simoy}

\ead{ignacio.simoy@gmail.com}

\address[ecosistemas]{Instituto ECOSISTEMAS, Facultad de Ciencias Exactas, Universidad Nacional del Centro de la Provincia de Buenos Aires, Tandil, Argentina. \protect\\}

\address[pladema]{Instituto PLADEMA, Facultad de Ciencias Exactas, Universidad Nacional del Centro de la Provincia de Buenos Aires, Tandil, Argentina.  \protect\\}

\address[conicet]{Consejo Nacional de Investigaciones Científicas y Técnicas, Argentina.}

\author[inenco]{Juan Pablo Aparicio}
\ead{juan.p.aparicio@gmail.com}

\address[inenco]{Instituto de Investigaciones en Energ\'ia no Convencional (INENCO), Consejo Nacional de Investigaciones Cient\'ificas y T\'ecnicas (CONICET),
Universidad Nacional de Salta, Av. Bolivia 5100, 4400 Salta, Argentina.}

\begin{abstract}
Superspreading, in many cases is due to individual behavior and plays an important role in the dynamics of infectious diseases.  In this work, we explored the potential effects of super-spreaders in a socially structured population for a directly transmitted disease such as COVID-19. We developed a stochastic agent-based model where the individuals belong to households and share workplaces or classrooms with other individuals. Besides those repeated and close contacts, individuals may also have a daily number of random casual contacts. In our model, super-spreaders have a significantly larger number of these casual contacts than the rest of the population. We also considered the effect of closing schools as locations where superspreading events usually take place. 

Different scenarios were simulated, considering different population distributions. The results were compared using as the epidemiological indicators the epidemic peak, the time at the peak, and the epidemic final size. We show that the population's social structure is a key factor to take into account to evaluate the effect of super-spreaders in the disease dynamics.

\end{abstract}


\begin{keyword}
COVID-19 \sep Super-spreaders \sep Mathematical model with social structure \sep Stochastic model

\MSC[2020] 90B15 \sep 92B05 \sep 92D25 \sep 92D30
\end{keyword}

\end{frontmatter}

\section{Introduction}\label{sec1}

Behavior is one of the main drivers of disease dynamics. Superspreading may be due to unusually high individual infectiousness, but in most cases is due to individual behavior. Superspreading events are also of great epidemiological relevance. In this case, superspreading takes place in one location at some point of time (see, for example, \cite{Liu2020}). Schools, on the other hand, are locations prone to producing superspreading events regularly. 

In this work, we explore the effect of superspreaders on disease dynamics considering a simple transmission model inspired on COVID-19 \cite{Cave2020}. Two sources of superspreading were considered: Schools and individuals with a large number of daily casual contacts.

Super-spreaders were first introduced in the study of sexually transmitted diseases in the classical work of Yorke \& Hethcote \cite{yorke1978} on core-group disease dynamics modeling. But superspreading events were observed in all types of diseases. For direct transmitted diseases, a usual approach is to consider that the distribution of contacts of the individuals in the population has a heavy tail like as in a power-law distribution \cite{lloyd-smith2005,yoon2026covid}.  A recent review of COVID-19 superspreading can be found in \cite{wegehaupt2023superspreading}.

Some mathematical models analyze the effects of super-spreaders in the COVID-19 disease dynamics. For example, \cite{Reich2020} developed a scale-free network model, while in \cite{Ndairou2020,mushanyu2022modelling} a deterministic ordinary differential equation model was used, where super-spreaders are characterized by a larger value of the transmission parameter. A fractional order derivatives equations approach can be found in \cite{khalighi2025fractional}.

On the other hand, there are some models in the literature considering the social structure, such as households and schools explicitly (see for example \cite{ouboter2016} and references therein). However, the effect of super-spreaders on the disease dynamics, considering models with social structure, is a characteristic that has not been fully explored in the literature.

In a previous work, we developed a stochastic agent-based model for COVID-19 disease dynamics which incorporates a basic social structure to simulate different control strategies in mid-size cities, but without considering super-spreaders \cite{simoyaparicio2022}. Here, we considered a simpler version of this model (by reducing the number of epidemiological classes) to study the effect of super-spreaders on disease dynamics. As in \cite{simoyaparicio2022}, the population is structured in households, workplaces, schools, and stores. To take into account the different house sizes that can exist in different cities, three cases were considered for the distribution of inhabitants per house: two considering the empirical distribution observed for two Argentinian cities and one hypothetical case. In addition to the contacts that any person has in those environments we assumed that individuals also have some average number of daily casual contacts with randomly chosen persons. 

In our model, super-spreaders are a small fraction of the population having a significantly larger number of casual contacts than the rest of the individuals. Average infectiousness is the same for any individual; therefore, super-spreaders differ from the rest of the population only in their differential behavior. 

To quantify its effect on the infection dynamics, we calculated some epidemic indicators, such as the peak of the curve of infected, the time at which it is reached, and the epidemic final size for the different population distributions considered.

This paper is arranged as follows. In the next section, we describe the population structure and its dynamics, the epidemiological classes considered in the model, the disease transmission dynamics, and the simulation procedure. In Section \ref{num_results} we present the parameters and scenarios considered for the simulations, as well as the numerical results obtained for each of them. Finally, the discussion of the results and the conclusions are presented in Section \ref{sec:dis_con}.

\section{Modeling disease transmission.}

\subsection{Population structure and dynamics} \label{sec:population_structure}

The model considered a population with a social structure. People divide their time in different places, like houses, workplaces, supermarkets (or stores), and schools. For the distribution of the number of inhabitants per house and workers in the workplaces, different cases were considered as explained in Sec. \ref{sec:population_distribution}. Some of these workplaces were considered as stores (1 per 100 persons). Each of these places has its staff and is visited by individuals of the population with some frequency. We considered that 25\% of the population is attending school, and they are grouped in classrooms with 30 students and one teacher. Each school has 10 classrooms. Both individuals in their jobs and students in schools are randomly distributed.

Each person has a daily routine depending on whether they attend school or work. The entire population leaves their homes at 7 am and goes to their workplaces or schools. People are in school until 2 pm. During a school day, people are in the classroom all the time, except for a half-hour break, when everyone in the same school is mixed together. On the other hand, the persons who do not work in schools stay at their workplace until 4 pm, except for the store workers who are there until 5 pm. After leaving their workplace or school, one person per house (chosen at random) may spend one hour in a store (one visit to stores per household and no more than one visit every four days).

Therefore, each person has a group of close and frequent contacts constituted by their housemates and workmates/classmates. In addition, each person is in contact with the people sharing a store. On the other hand, we considered that each person has a number of casual contacts during the day, representing the contacts they can have, for example, on public transportation or in other public areas. We considered that a super-spreader is a person who has a large number of casual contacts, and the super-spreaders are only a small fraction of the population. 

\subsection{Modeling disease transmission and progression.} \label{sec:mdtap}

\begin{figure}[ht]
    \centering
    \includegraphics[width=0.8\textwidth]{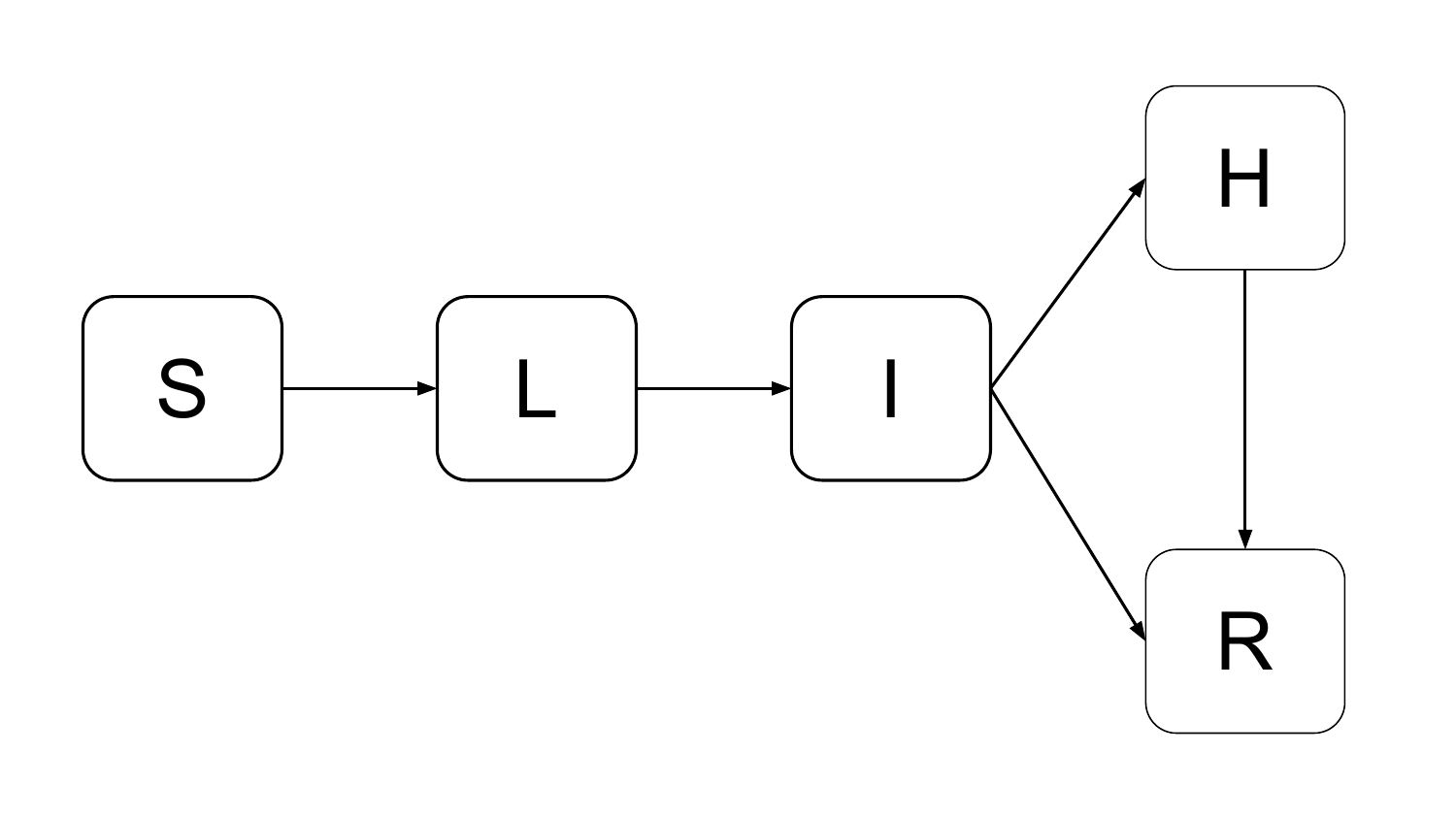}
    \caption{Progression in the epidemiological classes. Susceptible (S), Latent (L), Infectious (I), Hospitalized (H), Recovered (R).}
    \label{fig:estados-inf}
\end{figure}

The model is structured in five different epidemiological classes  (Fig. \ref{fig:estados-inf}). A susceptible individual becomes infected through contact with an infectious individual. From infection to recovery, the infected individual goes through different states. First, the infected individual spends a period of time in a latent state, during which the individual is infected but not infectious. After the latency period, individuals become infectious and could be hospitalized at the rate $r_h$. These individuals are in the hospital and have no contact with any individual in the population. After a period of time, both infectious and hospitalized individuals recover from the infection. As we do not consider composition changes in households or workplaces, there is no difference between dead or recovered individuals. In fact, we are interested in the short-term dynamics, and therefore, all births and deaths are neglected. According to \cite{Li2020}, the time periods spent in each infected class have a bell-shaped distribution. For that reason, we considered Gamma distributions for these periods (see section  \ref{sec:parametros} for parameter values).

To determine which individual will be hospitalized, we considered that an infectious individual is hospitalized at a constant rate $r_h$. Thus, the probability of hospitalization in a period of time $\Delta t$ is given by $1 - e^{-r_h \Delta t}$.

The disease transmission is modeled as follows. We considered that the probability $\rho$ that a susceptible individual becomes infected depends on the environment in which contact occurs. The probability of transmission is decomposed into a maximum value (corresponding to intra-household transmission, $\beta_H$) weighted by a coefficient that depends on the environment's type ($\rho_j$). Thus, the probability that a susceptible individual becomes infected by contact with an infectious individual in the environment $j$ during an interval of time $\Delta t$ is given by 
\begin{equation}
    \rho = 1 - e^{-\beta_H \rho_j \Delta t}.
\end{equation}

For the simulations presented in this work, we considered that the maximum probability of transmission per contact takes place into the houses ($\rho_H = 1$). In contrast, for the other environments, we considered a reduced probability of transmission given by  $\rho_W = 1/3$ in workplaces (including stores), $\rho_S = 1/8$ in schools, and  $\rho_{St}=1/4$ in stores. In the case of the casual contacts, which do not occur in a specific place, the $\rho_H$ value is used. An analysis about how $\rho_j$ values affect the transmission dynamics can be seen in \cite{simoyaparicio2022}.

\subsection{Simulation  procedure.} \label{sec:simulation_procedure}

To simulate the disease transmission in an interval of time $\Delta t$, we proceeded as follows. Consider a susceptible individual in the environment $j_i$, where $j \in \{H, W, S, St\}$ and $i$ indicates a specific place of type $j$. At each time step $\Delta t$, the number of infectious persons in the environment $j_i$ is calculated (called it $I_{j_i}$), and a (pseudo) random number $u$ with uniform distribution in the interval (0,1) is generated. If $u < 1 - e^{-\beta_H \rho_j I_{j_i} \Delta t}$, the susceptible individual becomes infected and their epidemiological state becomes latent. If the simulation time coincides with a school break, and the susceptible individual is in a school, $I_{j_i}$ is considered as the number of infectious persons in the entire school and not only in his classroom. Transmission of the disease can only take place in environments with infectious individuals in it. For the simulations presented in this work, a time step $\Delta t$ equal to half an hour was considered.

On the other hand, daily casual contacts were modeled as follows. If $n_{cc}$ is the average number of casual contacts an individual (called $P$) has in a day, then in a period of time $\Delta t$, we assumed that this person would have a number $k$ of casual contacts drawn from a Poisson distribution with parameter $\lambda = n_{cc} \Delta t$. Then $k$ individuals are selected at random from the population (excluding hospitalized individuals). If the individual $P$ is susceptible, we check whether or not any of their $k$ casual contacts is infectious and, in such a case, if transmission may take place according to the probability $ 1 - e^{-\beta_H \Delta t_{cc}}$, where $\Delta t_{cc}$ is the duration of the casual contact. Similarly, if the individual $P$ is infectious we check the epidemiological state of the $k$ casual contacts selected, and for those susceptible, the transmission may take place as described above. For the simulations presented in this work, a $\Delta t_{cc}$ equal to 1 hour was considered.
 
Waiting periods in the different epidemiological classes were simulated in the following way. For each newly infected individual, we draw a pseudo-random number from the corresponding Gamma distribution. This simulated value of the latency period ($\tau_L$), plus the current time $t$, was stored in the variable $T\_ change$. In all cases, $T \_ change$ is a future time at which the individual will change their epidemiological status.

When the current time $t$ becomes greater than or equal to $T \_ change$, the epidemiological state of the individual changes from latent to infectious. In a similar way, a waiting time in this stage ($\tau_{I}$) is generated at random according to the corresponding Gamma distribution and stored in $T\_ change$ as the actual time plus this new waiting time.  

Infectious individuals can be hospitalized depending on the hospitalization rate $r_h$. When an individual is in the infectious class, during the infectious period, a random number $u$ in the interval (0,1) is generated at each $\Delta t$. If $u < 1 -  e^{-r_h \Delta t}$ this infectious case is hospitalized. In this case, a random hospitalization time is generated according to the corresponding Gamma distribution. This procedure to determine hospitalization allows a person to be hospitalized at any moment during her infectious phase, giving more realism to the model. If at the end of the waiting time in the infectious phase the individual was not hospitalized, he recovers from the infection. 

\section{Numerical results} \label{num_results}

\subsection{Population structure distribution} \label{sec:population_distribution}

\begin{figure}[ht]
\includegraphics[width=0.49\linewidth]{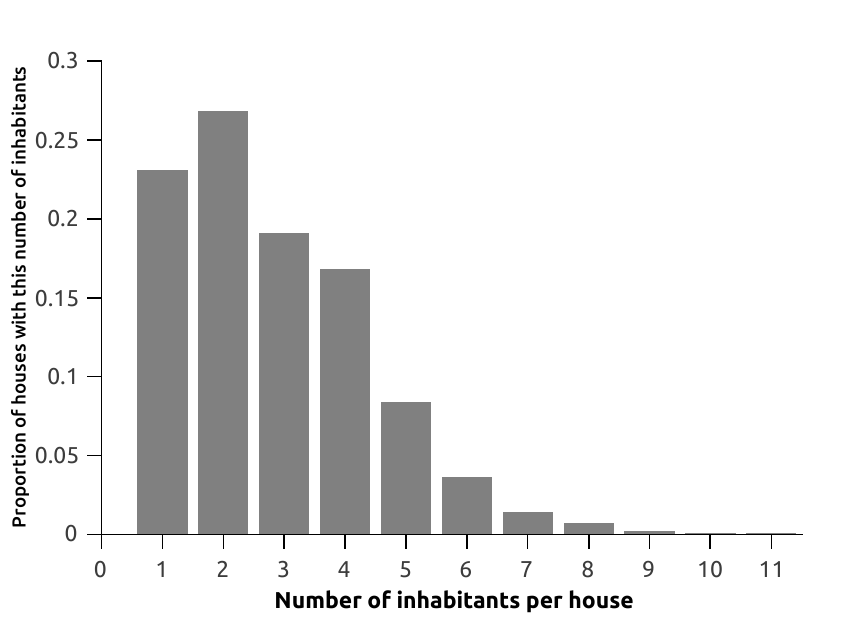}  
\includegraphics[width=0.49\linewidth]{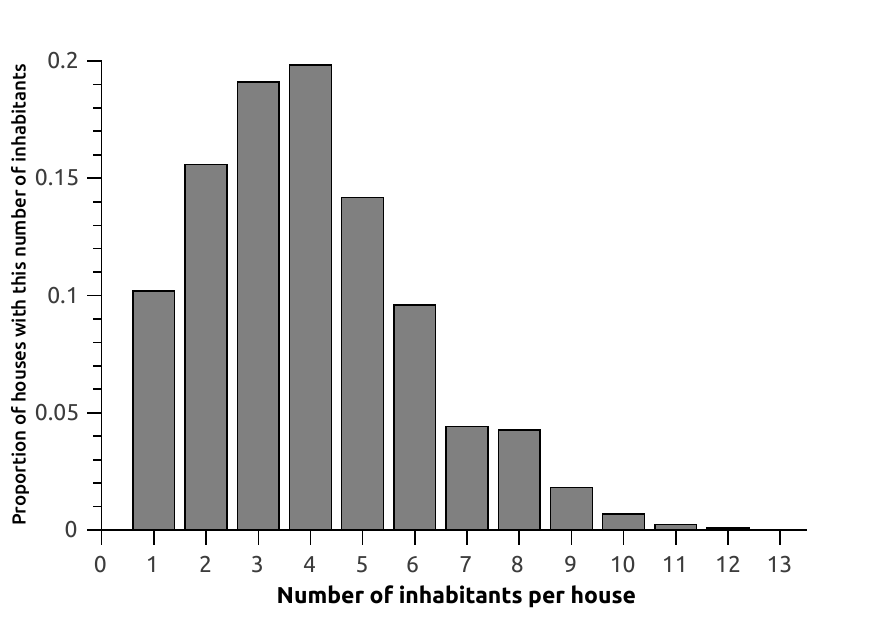}  
\caption{Distribution of inhabitants per house for the cities of Tandil (left) and La Banda (right) in Argentina according to \cite{CENSO} } \label{fig:tandil-labanda}
\end{figure}

We considered a population of 100,000 individuals and three different cases to distribute the number of inhabitants per house and the members in each workplace. In two of them, the distribution of inhabitants per house corresponds to the empirical distribution observed for two Argentinian cities with approximately 100 thousand inhabitants (Tandil in the province of Buenos Aires and La Banda in the province of Santiago del Estero) according to \cite{CENSO}. In the case of Tandil (Fig. \ref{fig:tandil-labanda} - left), the mean of the distribution is equal to 2.81 inhabitants per house, while in the case of La Banda (Fig. \ref{fig:tandil-labanda} - right), this value is equal to 3.97. In both cases, Tandil and La Banda, a Poisson distribution with a mean of 8 (truncated from 1 to 15) was considered for the members of the workplaces. We assumed this distribution for the number of workers in workplaces because no data are available on Argentina's workplace size distribution. In the third case, denominated {\it homogeneous case}, we considered that each house has 4 inhabitants and each workplace has 8 members. 

As mentioned before, some workplaces were considered as stores (1 per 100 persons). In all cases considered, each store has a staff of 8 workers. 

Since 25\% of the population is considered attending school, we have 834 classrooms (30 students and one teacher each). The rest of the population is divided into 8000 store workers and 66166 regular workers.

It is important to mention that our intention is not to simulate or reproduce the disease dynamics observed in Tandil and La Banda, but to consider realistic population distributions and show how the differences in household distributions may influence the disease dynamics.

\subsection{Model parameters}\label{sec:parametros}

The waiting times in each epidemiological class were assumed to follow a Gamma distribution (according to \cite{Li2020}), with the mean and variance listed in Table \ref{tab:mean-variance}. For the latent period, a mean of 4 days and a variance of 4 days were considered, which is in the range reported by other published studies \cite{Li2020, Lauer2020, Kucharski2020}. The duration of the infectious period of the disease is currently unclear, and estimates vary in the literature. Here, we considered a mean duration of 7.5 days with a variance of 9 days \cite{Zhao2020, zhao2020staggered, Ivorra2020, WHO2020, He2020}. For the hospitalization time, we consider a distribution based on the data observed for Argentina \cite{MINSAL}. In all cases, the distributions were truncated with a minimum value of 1 day. Thus, all individuals spend at least 1 day in any of these epidemiological classes. In addition, maximum values of 15 and 20 days were considered for the latent and infectious periods, respectively. 

\begin{table}[ht]
\centering
\begin{tabular}{ccc}
\hline
\textbf{Epidemiological class} & \textbf{Mean} & \textbf{Variance} \\ \hline
Latent & 						4 & 4 \\
Infectious &		7.5 & 9 \\
Hospitalized &				12 & 72 \\ \hline
\end{tabular}
\caption{Mean and variance in days for the waiting times in each epidemiological class. }\label{tab:mean-variance}
\end{table}

The value of $\beta_H$ was estimated considering the reported values for the secondary attack rate, as is detailed in the \ref{AppendixA}. The proportion of undetected cases and the proportion of hospitalized detected cases depend on several factors, and there are a lot of estimates about them. The value of $r_h$ can be interpreted as follows. A value of $r_h = 0.0157$ represent that, in average, a proportion of 1/9 of infectious individuals is hospitalized. This value represents a situation where 2/3 of the cases are undetected (similar value as reported in \cite{Poletti2020}) and  1/3 of the detected cases are hospitalized, a value in the range with the reported in \cite{Zhao2020, CDC, Moghadas2020} and likely an upper limit. A detailed analysis of the choice of the values of these parameters and how they affect the infection dynamics can be seen in \cite{simoyaparicio2022}.

\begin{table}
\centering
\begin{tabular}{c p{7cm}c}
\hline
\textbf{Parameter} & \textbf{Description} & \textbf{Value} \\ \hline
$r_h$ & Hospitalization rate of infectious cases. & 0.0157/days \\
$\beta_H$ & Maximum risk of transmission per contact and per unit of time &0.1437/days \\
\hline
\end{tabular}
\caption{Parameter values used in simulations.} \label{tab:parameters}
\end{table}

\subsection{Scenarios considered}

To evaluate the effect of super-spreaders in the disease dynamics, different scenarios were simulated. It is important to mention that heavy tailed distributions, like the degree distribution of a scale-free network, are a common framework for modeling super-spreaders. These complex networks may be approximated by simpler networks consisting of only two homogeneous populations, a large population with a number of contacts close to the mean number of contacts, and a small population (less than ten percent of the total population) of super-spreaders with a significantly higher number of contacts \cite{rafo2020}. In this sense, super-spreaders constitute a small fraction of the population.

According to that, a fixed percentage of 7\% of the population was considered super-spreaders, having a significantly larger number of daily casual contacts than the rest of the population. The daily number of casual contacts of the non-superspreading population was considered equal to 5. Then, two situations were simulated: a regular situation in which the population maintains its daily routine, and another situation in which the schools are close and, therefore, the school-age population and the teachers do not attend school. A summary of the scenarios considered is listed in Table \ref{tab:scenarios}. As shown in Table \ref{tab:scenarios}, E1 and E4 correspond to a baseline situation in which there are no super-spreaders in the population. Each of these scenarios was simulated considering the different population distributions detailed in Sec. \ref{sec:population_distribution}. 

\begin{table}[ht]
\centering
\begin{tabular}{ccc} 
\hline
\textbf{Scenario} & \textbf{Schools} & \begin{tabular}{cc} \textbf{Daily casual contacts} \\ \textbf{of super-spreaders} \end{tabular}  \\ \hline
E1			& Open & 5 \\
E2			& Open & 25 \\
E3			& Open & 50 \\ \hline
E4			& Close & 5 \\
E5			& Close & 25 \\
E6			& Close & 50 \\ \hline
\end{tabular}
\caption{Description of the scenarios considered for the simulations. E1 and E4  correspond to a population with a homogeneous distribution of casual contacts without super-spreaders. } \label{tab:scenarios}
\end{table}

\subsection{Quantifying the super-spreaders role}

In order to quantify the role of super-spreaders in disease dynamics, we considered different indicators. First of all, we analyzed how the incorporation of super-spreaders in the population affects the epidemic peak, the time at which this is reached, and the epidemic final size (Sec. \ref{sec:ep_and_efs}). Another indicator analyzed was the proportion of casual infections involving super-spreaders of the total number of infections in casual contacts (Sec. \ref{sec:casual_infections}). Finally, how the distribution of casual contacts affects the disease dynamics, in particular the epidemic final size, was also quantified (Sec. \ref{sec:distribution}).

\subsubsection{Epidemic peaks and epidemic final sizes}\label{sec:ep_and_efs}

For each scenario and each household distribution, 40 simulations were realized. The mean of these values and the 95\% CI are shown in Tables \ref{tab:pico}, \ref{tab:time} and \ref{tab:efs}. We considered the sum of infectious and hospitalized individuals for the epidemic peak that is $I(t) + H(t)$. 

\begin{table}[ht]
\begin{tabular}{cccc}
\hline
Scenario & Tandil & La Banda & Homogeneous case \\
				& mean (95\% CI) & mean (95\% CI) & mean (95\% CI) \\ \hline
E1 & 24139 (24090; 24188) & 29108 (29040; 29177) & 24946 (24886; 25006) \\
E2 & 25885 (25832; 25939) & 30756 (30701; 30810) & 26776 (26721; 26832) \\
E3 & 28078 (28020; 28136) & 32649 (32594; 32704) & 28962 (28913; 29011) \\ \hline
E4 & 16298 (16232; 16364) & 22176 (22121; 22230) & 16994 (16945; 17043) \\ 
E5 & 18801 (18729; 18874) & 24354 (24287; 24422) & 19543 (19490; 19597) \\
E6 & 21775 (21696; 21816) & 27063 (26999; 27127) & 22642 (22577; 22701) \\ \hline
\end{tabular}
\caption{Peak of the epidemic for each scenario and each distribution of the population considered.}\label{tab:pico}
\end{table}

\begin{table}[ht]
\begin{tabular}{cccc}
\hline
Scenario & Tandil & La Banda & Homogeneous case \\
				& mean (95\% CI) & mean (95\% CI) & mean (95\% CI) \\ \hline
E1 & 94.73 (91.79; 97.66) & 83.98 (81.7; 86.25) & 96.4 (93.64; 99.16) \\
E2 & 87.48 (85.56;	89.39) & 78.43 (77.04; 79.81) & 89.08 (86.54; 91.61) \\
E3 & 82.03 (80.02;	84.03) & 73.75 (71.48; 76.02) & 82.13 (80.22; 84.03) \\ \hline
E4 & 125.63 (121.46; 129.79) & 102.325 (99.15;	105.50) & 128.33 (124.85; 131.8) \\ 
E5 & 111.8 (109.04; 114.56) & 96.975 (94.26;99.69) & 115.33 (112.05; 118.6) \\
E6 & 100.65 (96.99;	104.31) & 88.95 (85.46;	92.44) & 103 (100.05; 105.95)  \\ \hline
\end{tabular}
\caption{Duration from source case introduction to peak for each scenario and each distribution of the population considered.}\label{tab:time}
\end{table}

\begin{table}[h]
\begin{tabular}{cccc}
\hline
Scenario & Tandil & La Banda & Homogeneous case \\
				& mean (95\% CI) & mean (95\% CI) & mean (95\% CI) \\ \hline
E1 & 90740 (90696; 90783) & 95006 (94978; 95033) & 94470 (94437; 94503) \\
E2 & 91906 (91863; 91948) & 95645 (95613; 95677) & 95243 (95219; 95266) \\
E3 & 92915 (92882; 92947) & 96155 (96132; 96178) & 95857 (95826; 95889) \\ \hline
E4 & 83298 (83225; 83370) & 90967 (90920; 91014) & 88517 (88454; 88580) \\ 
E5 & 85980 (85915; 86046) & 92317 (92264; 92369) & 90622 (90569; 90675) \\
E6 & 88089 (88027; 88150) & 93406 (93373; 93440) & 92205 (92163; 92248)\\ \hline
\end{tabular}
\caption{Epidemic final size for each scenario and each distribution of the population considered.}\label{tab:efs}
\end{table}

\begin{figure}[ht]
    \centering
    \includegraphics[width=\textwidth]{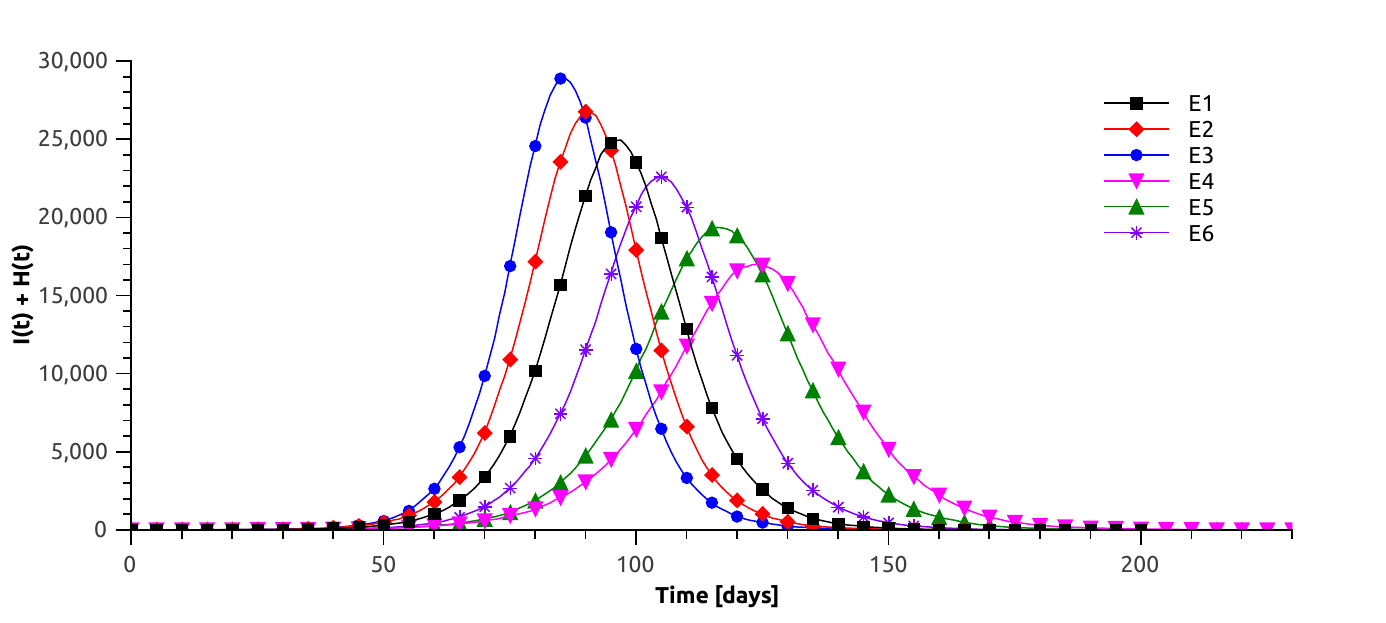}
    \caption{Typical epidemic curve $I(t) + H(t)$ for each scenario considering the homogeneous case population distribution. From highest to lowest the scenarios are: E3, E2, E1, E6, E5, E4. }
    \label{fig:I(t)-HOMO}
\end{figure}

From Tables \ref{tab:pico}, \ref{tab:time}, and \ref{tab:efs}, we can see that the scenario with the highest number of casual contacts with closed schools (E6) always has better indicators than the baseline scenario with open schools (E1). That is a lower epidemic peak, a longer time from source case introduction to peak, and a smaller epidemic final size. In addition, as expected, we can see that as super-spreaders have more casual contacts, the indicators get worse, i.e., E2 have worse indicators than E1, and E3 has worse indicators than E2. The same happens when schools are closed, in scenarios E4, E5, and E6. All these situations occur independently of the population distribution in houses and workplaces. Typical epidemic curves resulting from only one simulation for each scenario for the homogeneous case are shown in Fig \ref{fig:I(t)-HOMO}.

In Table \ref{tab:pico}, we show that when schools are open, the incorporation of super-spreaders increases the epidemic peak by approximately 7\% to 16\%, depending on the average number of daily casual contacts assigned to super-spreaders, in the cases of Tandil and the homogeneous case. While, in the case of La Banda, this increase is smaller, being 5.6\% and 12\% respectively. When schools are closed a similar, but amplified situation occurs. The increase in the epidemic peak due to super-spreaders is between 15\% and 33\% approximately, in the cases of Tandil and the homogeneous case. In the case of La Banda, the increases are 10\% and 22\%, respectively.

In the case of the epidemic final size (Table \ref{tab:efs}), we can see that the introduction of super-spreaders has a greater effect in the scenarios with closed schools (E4, E5, and E6), similar to what happened with the epidemic peak, as mentioned above. In this sense, Tandil is the case most affected by the introduction of super-spreaders, reaching an increase in the final size of the epidemic equal to 5.75\% when scenarios E6 and E4 are compared. This increase is 4.16\% in the homogeneous case and 2.68\% in the case of La Banda.

\begin{figure}[ht]
    \centering
    \includegraphics[width=0.55\textwidth]{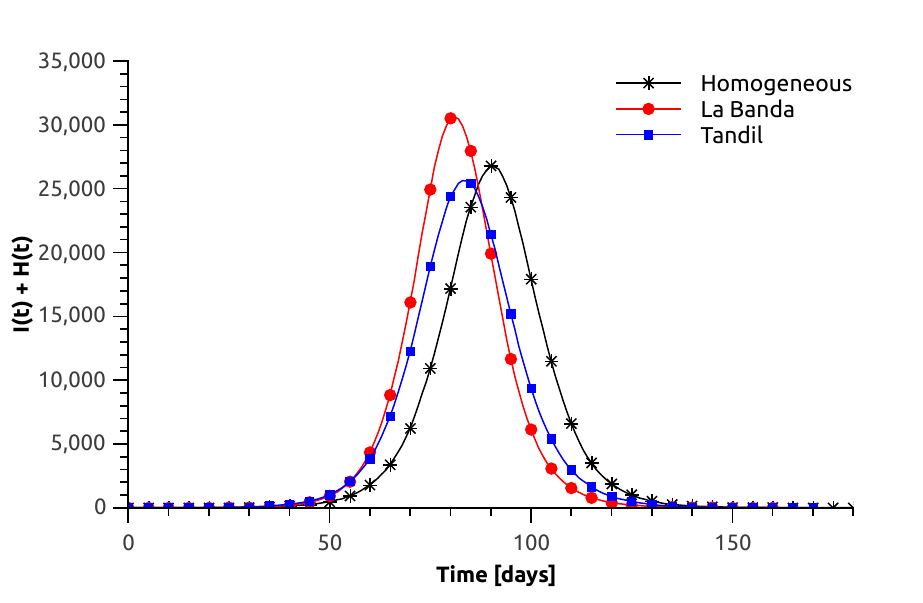}\includegraphics[width=0.55\textwidth]{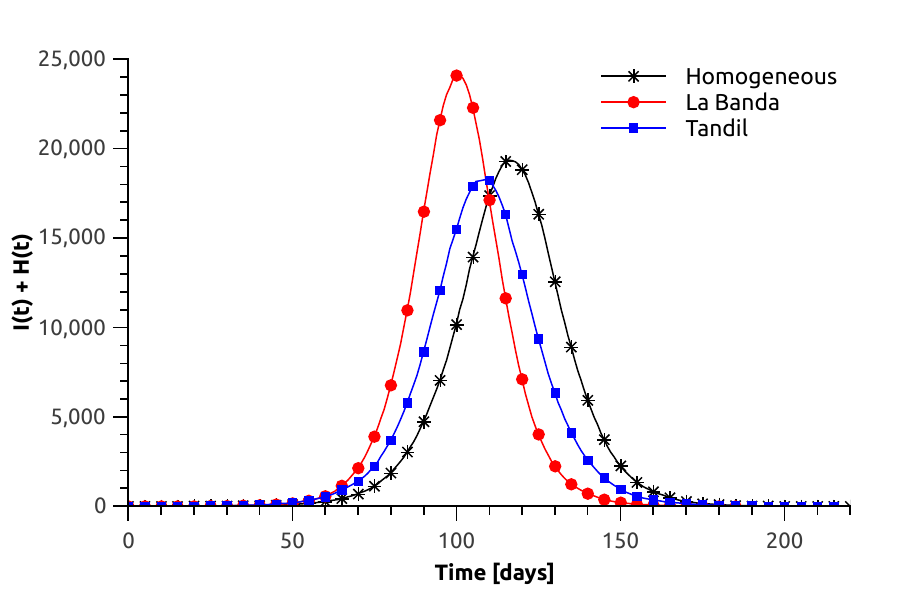}
    \caption{Typical epidemic size for scenario E2 (left) and E5 (right)  for the three population distributions considered. From highest to lowest, the population distributions are: La Banda, the homogeneous case and Tandil.}
    \label{fig:comparison}
\end{figure}

If the indicators for the different population distributions are compared, it can be seen that Tandil has a lower epidemic peak and a smaller epidemic final size. The homogeneous case is in the second place, and the last one is La Banda with the highest epidemic peak and the biggest epidemic final size. This situation is due to how the population is distributed in homes and workplaces. A comparison of the different population distributions considering scenarios E2 and E5 is shown in Fig. \ref{fig:comparison}.

La Banda and the homogeneous case have approximately the same mean size of houses (3.94 and 4, respectively) and workplaces (8 in both cases). Thus, the contribution in the disease dynamics of the non-zero variance of La Banda in both distributions worsens the epidemic indicators. Given that the mean house size in Tandil (2.81) is notoriously smaller than the other two cases, the contribution of the variance to the spread of the epidemic is not so great, so that its indicators are lower than those of La Banda and the homogeneous case.

\subsubsection{Super-spreaders contribution to casual infections}\label{sec:casual_infections}

Other indicator used to quantify the contribution of super-spreaders was the proportion of casual infections involving super-spreaders of the total number of casual infections. 

According to the scenarios considered, we can see that the amount of infections caused by casual contacts is less in the scenarios in which the schools are open than in those in which the schools are close (Tables \ref{tab:estadistica-contactos-tandil}, \ref{tab:estadistica-contactos-labanda}, and \ref{tab:estadistica-contactos-C3}) considering the same situation of super-spreaders. The contribution of the casual contacts to the total number of infections (epidemic final size) is not equal in each situation. In the case of Tandil, this contribution is greater than in the other two cases for all scenarios, representing 28.47\% of the infections in scenario E6. This was to be expected, taking into account the population distribution in houses and workplaces in each city.

\begin{table}[ht]
\centering
\begin{tabular}{ccccc}
\hline
\textbf{Scenario} & \multicolumn{2}{c}{ \begin{tabular}{c} \textbf{Infections caused by} \\ \textbf{casual contacts} \end{tabular} } & \multicolumn{2}{c}{ \begin{tabular}{c} \textbf{Infections during} \\ \textbf{casual contacts produced} \\ \textbf{ by super-spreaders} \end{tabular} } \\ \hline
E1 & 14870 (14833;	14907) & 16.39\% & - & - \\
E2 & 18278 (18245;	18312) & 19.89\% & 4883 (4859; 4908) &   26.71\% \\
E3 & 22017 (21979;	22055) & 23.7\%  & 9241 (9214; 9267) & 41.97 \% \\ \hline
E4 & 16859 (16820;	16898) & 20.24\% & - & - \\ 
E5 & 20801 (20750;	20853) & 23.61\% & 5641 (5617; 5664) & 27.11\%\\
E6 & 25075 (25026;	25125) & 28.47\% & 10585 (10552; 10618) & 42.21\%\\ \hline
\end{tabular}
\caption{Amount of infections caused by casual contacts and how many of these were caused by super-spreaders in each scenario for the case of Tandil. Mean (95\% CI), percentage of the total infections, and percentage of the total infections caused by casual contacts.} 
\label{tab:estadistica-contactos-tandil}
\end{table}

\begin{table}[ht]
\centering
\begin{tabular}{ccccc}
\hline
\textbf{Scenario} & \multicolumn{2}{c}{ \begin{tabular}{c} \textbf{Infections caused by} \\ \textbf{casual contacts} \end{tabular} } & \multicolumn{2}{c}{ \begin{tabular}{c} \textbf{Infections during} \\ \textbf{casual contacts produced} \\ \textbf{ by super-spreaders} \end{tabular} } \\ \hline
E1 & 13332 (13297; 13369) & 14.03\% & - & - \\
E2 & 16306 (16270; 16343) & 17.05\%  & 4375 (4354;	4396) & 26.83\% \\
E3 & 19679 (19638; 19720) & 20.47\% & 8244 (8219;	8268) & 41.89\% \\ \hline
E4 & 15396 (15364; 15429) & 16.92\% & - & - \\ 
E5 & 18817 (18781; 18852) & 20.38\% & 5081 (5054;	5109) & 27.00\%\\
E6 & 22542 (22498; 22587) & 24.54\% & 9485 (9452;	9518)  & 42.07\%\\ \hline
\end{tabular}
\caption{Amount of infections caused by casual contacts and how many of these were caused by super-spreaders in each scenario for the case of La Banda. Mean (95\% CI), percentage of the total infections, and percentage of the total infections caused by casual contacts.} 
\label{tab:estadistica-contactos-labanda}
\end{table}

\begin{table}[ht]
\centering
\begin{tabular}{ccccc}
\hline
\textbf{Scenario} & \multicolumn{2}{c}{ \begin{tabular}{c} \textbf{Infections caused by} \\ \textbf{casual contacts} \end{tabular} } & \multicolumn{2}{c}{ \begin{tabular}{c} \textbf{Infections during} \\ \textbf{casual contacts produced} \\ \textbf{ by super-spreaders} \end{tabular} } \\ \hline
E1 & 14476 (14441; 14511) & 15.32\% & - & - \\
E2 & 17777 (17744; 17809) & 18.66\% & 4795 (4772; 4818) & 26.97\% \\
E3 & 21392 (21355; 21430) & 22.32\% & 9042 (9010; 9075) & 42.27\% \\ \hline
E4 & 16720 (16681; 16760) & 18.89\% & - & - \\ 
E5 & 20542 (20493; 20591) & 22.67\% & 5531 (5504; 5558) & 26.93\%\\
E6 & 24543 (24512; 24574) & 26.62\% & 10363 (10335; 10392) & 42.22\%\\ \hline
\end{tabular}
\caption{Amount of infections caused by casual contacts and how many of these were caused by super-spreaders in each scenario for the homogeneous case. Mean (95\% CI),percentage of the total infections, and percentage of the total infections caused by casual contacts.} 
\label{tab:estadistica-contactos-C3}
\end{table}

If we consider that in scenarios E2 and E5, the super-spreaders (7\% of the population) have a mean of 25 casual contacts per day and the rest of the population a mean of 5, we can conclude that super-spreaders produce 27\% of the total casual contacts in a day. In the case of scenarios E3 and E6, this amount is near 42\%. According to the results in Tables \ref{tab:estadistica-contactos-tandil}, \ref{tab:estadistica-contactos-labanda} and \ref{tab:estadistica-contactos-C3} these percentages are reflected in the number of infections caused during a casual contact produced by super-spreaders. It is important to note that this result does not depend on how the population is distributed in houses and workplaces.

\subsubsection{Effect of casual contacts distribution.}\label{sec:distribution}

It may be interesting to determine if keeping the total number of casual contacts in the population constant, equivalent results can be obtained. When the expected number of daily casual contacts is 5 for regular people and 25 for super-spreader, we have a total of 640 hundred contacts assuming a 7\% of super-spreaders (cases E2). We may distribute this number of casual contacts differently. As an example, we considered a smaller population of super-spreaders (3.5\% of the total population) but with a higher mean number of daily casual contacts (45 in this example), a new case we call E2b. A similar exercise was done for the case with closed schools (cases E5 and E5b). To compare scenarios E2b and E5b with E2 and E5, respectively, 40 simulations of the extra scenarios E2b and E5b were performed for each population distribution in houses and workplaces. The results for the epidemic indicator are shown in Table \ref{tab:extra-scenarios}.

\begin{table}[ht]
\begin{tabular}{ccccc}
\hline
 & \multirow{2}{*}{Indicator} & Tandil & La Banda & Homogeneous case \\
				& & mean (95\% CI) & mean (95\% CI) & mean (95\% CI) \\ \hline
\multirow{3}{*}{E2b} 
& Peak & 25973 (25919; 26027) & 30856 (30802; 30909) & 26901 (26849; 26954) \\
& Time & 89.43 (86.88;	91.97) & 78.05 (76.45; 79.65) & 87.95 (86.02; 89.88) \\
& EFS & 91786 (91750; 91,821) & 95604 (95576; 95631) & 95207 (95182; 95232) \\ \hline
\multirow{3}{*}{E5b} 
 & Peak & 18917 (18870; 18963) & 24473 (24420; 24526) & 19720 (19675; 19766) \\   
 & Time & 109.03 (106.84;	111.21) & 98.23 (94.63; 101.82) & 113.88 (111.23; 116.52) \\
& EFS & 85756 (85713; 85798) & 92190 (92156; 92224) & 90430 (90391; 90469) \\  \hline
\end{tabular}
\caption{Peak of the epidemic, duration from source case introduction to peak (Time) and epidemic final size (EFS) for scenarios E2b and E5b for each distribution of the population considered.}\label{tab:extra-scenarios}
\end{table}

As before, the effect of super-spreaders on epidemic indicators is greater in the scenarios in which the schools are closed (E5b) than when they are open (E2b). If we consider the same school situation (closed or open), we can see that Tandil is more affected by the incorporation of super-spreaders, then the homogeneous case, and finally, La Banda.

In relation to the epidemic final size, we can see that it is always greater (in mean) in the original scenarios E2 and E5 than in E2b and E5b, respectively, for each population distribution considered. However, the difference of these means is never higher than 225 individuals. 

If the height of the epidemic peak is compared, we can see that the extra scenarios E2b and E5b always produce more height peaks (in means) than E2 and E5, respectively. As before, these differences are small, and they never exceed 200 individuals. 

Taking into account these results, we can conclude that in the scenarios analyzed, if a small group of the population concentrates a large number of casual contacts (E2b and E5b), the epidemic final size will be smaller than if the same number of casual contacts are distributed over more people (E2 and E5). However, in our case, the differences in the epidemic dynamics are imperceptible.

According to the distribution of casual contacts in scenarios E2b and E5b, super-spreaders produce approximately 24.5 \% of the total casual contacts that take place in a day. If we consider the total number of infections produced during casual contacts, we can see that the amount of those produced by super-spreaders agrees with the percentage mentioned above. Thus, the same results mentioned in Sec. \ref{sec:casual_infections} are obtained for scenarios E2b and E5b for each distribution of the population.

\section{Discussion and conclusions} \label{sec:dis_con}
In this work, we evaluated the effect of super-spreaders in disease dynamics using a stochastic agent-based model for a structured population, considering different population distributions in houses and workplaces. As mentioned before, the purpose of this model is not to reproduce exactly the infectious dynamics in a particular city but rather to analyze in a hypothetical situation the role of super-spreaders.

In most models of super-spreading, it is assumed that the distribution of contacts of the individuals in the population has heavy tails like in a power-law distribution (see, for example, Ref. \cite{lloyd-smith2005}). However, it is not always necessary to consider these types of continuous distributions, as essentially the same results may be obtained by dividing the population into two homogeneous subpopulations, one large population with a small average number of contacts and a small population of super-spreaders \cite{rafo2020} as we considered in this work.

The effect of super-spreaders dramatically changes depending on whether schools are open or not. The impact of super-spreaders in the epidemic peak, the time at which it is reached, and the final epidemic size is greater when the schools are closed than when they are open. This result is explained by the fact that the school-age population and teachers also act as super-spreaders when attending school, in according to the results obtained in \cite{sugisaki2013} for seasonal influenza in Japan.

In fact,  the effect of disease transmission in schools is higher than the effect of considering 7\% of super-spreaders, comparing the results obtained with schools open without super-spreaders and schools closed with 7\% of super-spreaders with 50 casual contacts each one. These results were obtained assuming no behavioral changes in the schools. However, in some cases, schools first opened with special protocols that changed usual behavior and, therefore reducing disease transmission.

For the parameter values considered in this work, epidemic final sizes, without super-spreaders, are about 90\%, and therefore no significant increases may be expected from super-spreaders. However, when super-spreaders are included, the disease spreads faster with higher peaks (see Fig. \ref{fig:I(t)-HOMO}).
According to the population distribution, we can see that La Banda has the worst epidemic indicators, the homogeneous case is in the second place, and Tandil has the best indicators. This situation can be explained by taking into account the mean and variance of the population distribution, as was mentioned in Sec. \ref{sec:ep_and_efs}. This is an expected result. For simpler networks with a negligible clustering coefficient, it is well known that the basic reproduction number depends on the mean and variance of the degree distribution. We could not obtain an expression for the basic reproduction number in our case, but a similar effect is observed.

If the number of infections caused by casual contacts is considered, we can see that the situation is reversed, with Tandil being the most affected and La Banda being the least. A general result, regardless of the population distribution, is that the infections during casual contacts produced by super-spreaders represent the percentage of casual contacts produced by them, as it was explained in Sec. \ref{sec:casual_infections}.

While the increase in the number of infections due to super-spreaders significantly affects disease dynamics, the distribution of the number of contacts does not seem to be so important in the numerically explored situations. When the subpopulation of super-spreaders is reduced from 7\% to 3.5\% of the total population (leaving the total number of casual contacts constant), we can see that the final epidemic size is smaller. However, in the analyzed cases, the differences in the epidemic dynamics are imperceptible.

In this work, we used a simple social structure where age was not explicitly modeled, and all individuals had the same susceptibility and infectiousness. Despite the simplicity of the social structure used, the results are quite different from those that can be obtained using a model without a social structure, considering the same average of effective contacts. A brief analysis of this situation is shown in \ref{AppendixB}. The potential effects of including heterogeneity in age and a hierarchical structure of neighborhoods on disease dynamics are a matter for future work.

\bigskip
\section{Acknowledgment}

This work was partially supported by grant CIUNSA 2023-2883. JPA and MIS are members of the CONICET. 

%


\bigskip\bigskip\bigskip\bigskip

\renewcommand{\bibname}{References}

\bibliographystyle{elsarticle-num}
\bibliography{biblio}

\appendix

\bigskip
\section{Estimation of $\beta_H$}
\label{AppendixA}

To estimate the $\beta_H$ value, we used the secondary attack rate (SAR), which is defined as the probability of an infection occurring among susceptible people within a specific group, such as households or close contacts \cite{Liu2020}.

As mentioned in Section \ref{sec:mdtap}, the probability which a susceptible individual become infected by contact with an infectious individual in a household during an interval of time $\Delta t$ is given by $$ \rho = 1 - e^{-\beta_H \Delta t} $$

\noindent Then,

\begin{equation}
    \beta_H = \frac{ln(1-\rho)}{\Delta t}
\label{eq:betaH}
\end{equation}

Taken into account the daily routine of the population and its distribution, the proportion of a day (in mean) that a person stay at home is equal to 0.643. Thus, if the mean infectious period is equal to 7.5 days, then 4.825 days is the mean infectious period that a person remains at home. 

Considering that, the procedure to calculate the SAR is the following. We consider a population of 10 individuals in which only one individual is infected. This individual will remain infected for a random period of time drawn from a gamma distribution with mean 7.5 and variance 9, as in Table \ref{tab:mean-variance}. Given a $\rho$ value, $\beta_H$ is calculated from Eq. (\ref{eq:betaH}) considering $\Delta t = 4.825$ days and this is used to calculate what proportion of the population become infected by the first infected individual in the population throughout their infectious period. This procedure is repeated 100 times and then the results are averaged. In this way, the mean proportion of people infected is the SAR corresponding to this value of $\rho$. A set of SAR values considering different values of $\rho$ are shown in Table \ref{tab:SAR}.

\begin{table}[ht]
    \centering
    \begin{tabular}{cc}
        \hline
        $\rho$ & SAR \\ \hline
        0.25 & 0.345 \\
        0.3 & 0.396 \\
        0.35 & 0.46 \\
        0.4 & 0.512 \\
        0.5 & 0.617 \\
        0.55 & 0.671 \\
        0.6 & 0.715 \\
        0.7 & 0.787 \\ \hline
    \end{tabular}
    \caption{Secondary attack rate for different values of $\rho$.}
    \label{tab:SAR}
\end{table}

For the simulations a $\rho=0.5$ was considered, resulting in a $\beta_H = 0.143732 $ from Eq. \ref{eq:betaH} according with \cite{Liu2020, Jing2020}.

\bigskip
\section{Differences in the infectious dynamics with and without social structure}
\label{AppendixB}

In this appendix, we analyze the differences in the infectious dynamics with and without social structure. For this, we considered a model without social structure where each individual will have an average number of daily contacts of one hour equal to the average number of contacts of the model with social structure, considering the population distribution used in the homogeneous case (Sec. \ref{sec:population_distribution}).

According to the structure and dynamics of the population (Sec. \ref{sec:population_structure}), each individual in the population spends the day in different places with different people. 

For example, a store worker spends 14 hours at home in contact with 3 persons with $\rho_H = 1$, and 10 hours at work in contact with 7 persons with $\rho_W = 1/3$ without considering the people who go shopping. In this way, we can consider that a store worker has, on average, $14*3 + 10*7*(1/3) = 65.33$ contacts of one hour with $\rho = 1$ during the day. Following the same reasoning, we can conclude that the rest of the workers (excluding teachers) have an average of 65.52 contacts of one hour with $\rho = 1$ during the day, while students and teachers (in scenarios where schools are open) have an average of 88.83. Considering the population's distribution, a person has a daily average of 71.52 contacts of one hour with $\rho = 1$. In these calculations, we ignored the time spent shopping. 

To simulate the disease dynamics in the population without social structure, we considered that the individuals only have a number of casual contacts, and all these contacts are chosen at random. The procedure for the simulations of these casual contacts is the same as that explained in section \ref{sec:simulation_procedure}, and the parameter values are the same as in the main text. 

According to the calculation on the average of contacts that an individual of the population has, we can see that in the scenario E1 (a baseline situation with schools open and without super-spreaders), an individual in the population has an average of 71 contacts (of one hour with $\rho = 1$) corresponding to the social structure and 5 corresponding to his casual contacts. Therefore, in a model without social structure, each individual in the population must have a number of casual contacts $n_{cc} = 76$.   

\begin{figure}
\includegraphics[width = \textwidth]{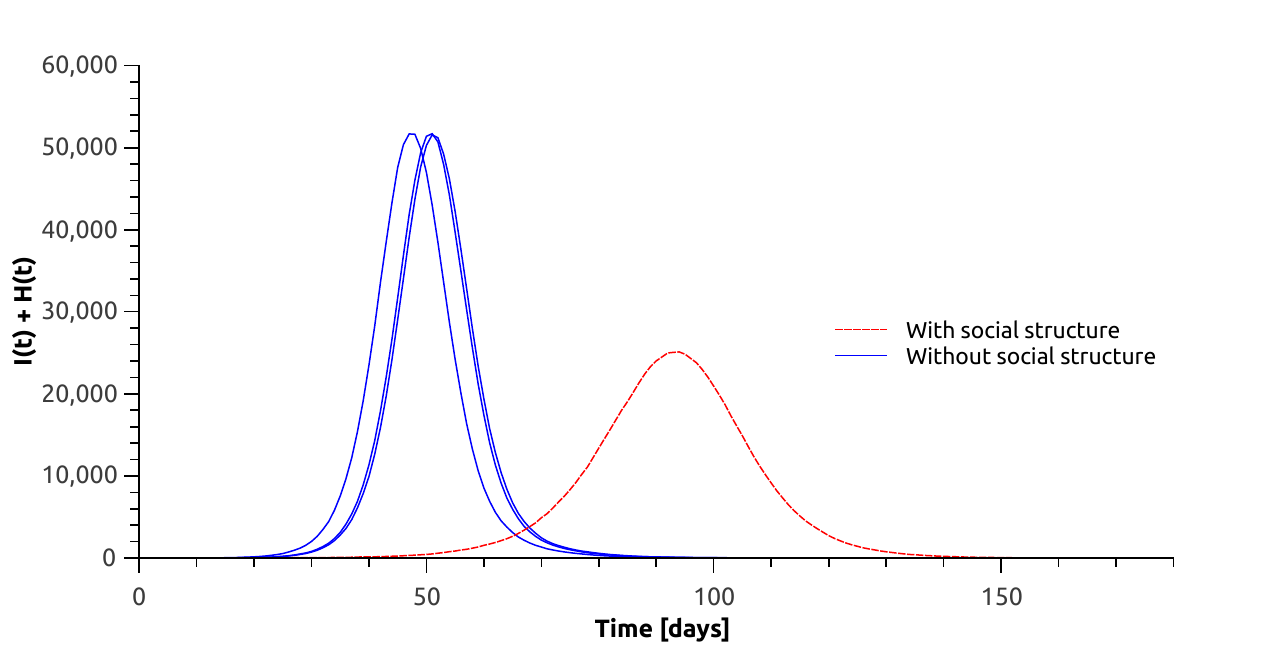}
\caption{Typical epidemic curves $I(t) + H(t)$ for scenario E1 considering (red dashed line) and without considering (blue solid lines) social structure.} \label{fig:I_homo}
\end{figure}

\begin{figure}
\includegraphics[width = \textwidth]{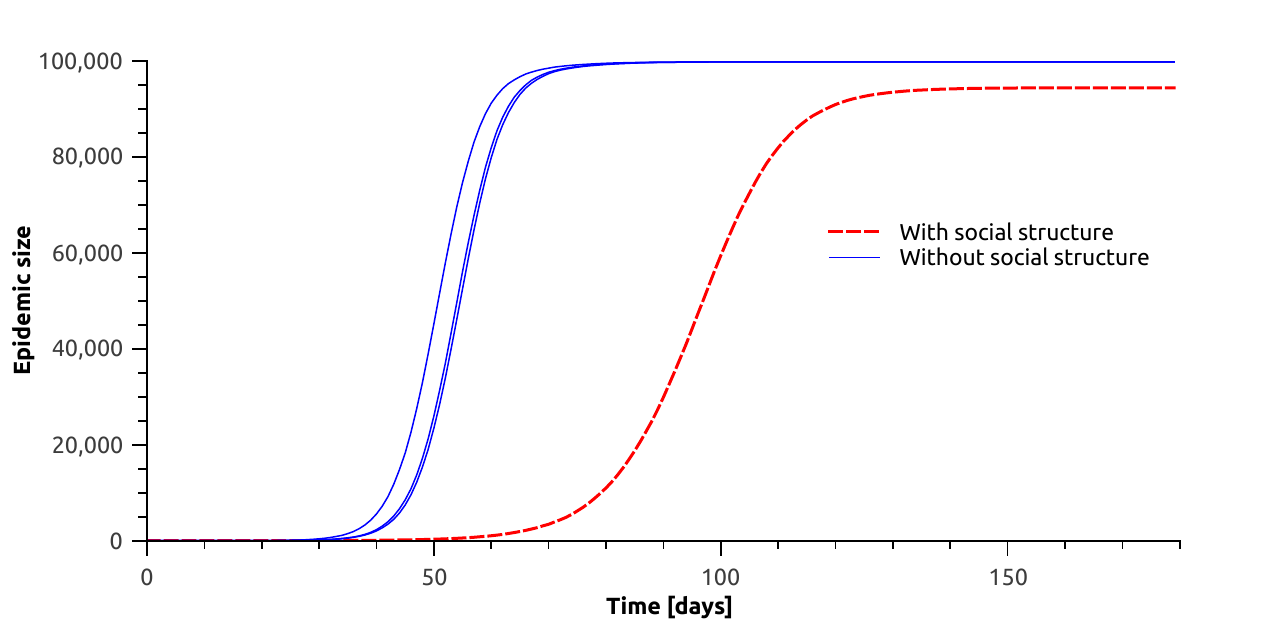}
\caption{Typical epidemic sizes $I(t) + H(t)$ for scenario E1 considering (red dashed line) and without considering (blue solid line) social structure.} \label{fig:R_homo}
\end{figure}

Figs. \ref{fig:I_homo} and \ref{fig:R_homo} show the typical epidemic curves and the typical epidemic size, respectively, for the scenario E1 with and without social structure. In the model without social structure, the epidemic spreads much faster through the population; the peak is higher and the final epidemic size too. In all cases, the results obtained in the model without social structure are not in the confidence intervals determined for the E1 scenario (see Tables \ref{tab:pico}, \ref{tab:time} and \ref{tab:efs}). 

The main difference between the two models is that in the model with social structure, the contacts are persistent. In contrast, in the model without social structure, the contacts represent a homogeneous mixed of the population. Therefore, models that consider social structure of the population produce lower epidemics. This is a well-known result, but we considered it important to show the differences in our particular model.

\end{document}